# Verification of Synthesized Attenuation Method in Indoor Environments

Jarosław Wojtuń[1], Tomasz Grasza[1], Jan M. Kelner[1], Cezary Ziółkowski[1], Radek Zavorka[2], Josef Vychodil[2], Jiri Blumenstein[2], Tomas Mikulasek[2], Ales Prokes[2],Aniruddha Chandra[3], Niraj Narayan[3]

[1] Institute of Communications Systems, Faculty of Electronics, Military University of Technology, Warsaw, Poland, *jaroslaw.wojtun@wat.edu.pl*

[2] Department of Radio Electronics, Brno University of Technology, Brno, Czech Republic

[3] ECE Department, National Institute of Technology, Durgapur, India

***Abstract*—Developing technologies utilizing millimeter-wave propagation and directional antenna systems necessitates research in diverse environmental conditions. Comparing research results from different research centers is significantly hampered by the antenna systems' varying direction and other parameters. This paper presents a method for transforming attenuation measurement results using directional antennas into those provided by an omnidirectional antenna system. This allows us to clearly assess the impact of various factors occurring in the propagation environment on the level of received signals. This approach allows us to analyze propagation phenomena based on a broad data set obtained in diverse measurement scenarios. In the developed method, attenuation transformation uses a multi-elliptical propagation model, and its effectiveness is assessed based on a comparative analysis of attenuation values resulting from measurements taken in a selected indoor environment.**

## I. Introduction

The utilization of millimeter-wave (mmWave) frequency bands, corresponding to the frequency range 2 (FR2) defined for fifth-generation (5G) and beyond sixth-generation (6G) systems, has become one of the fundamental enablers of high-capacity and ultra-dense wireless communication networks [1]. The vast amount of available spectrum in the mmWave range, typically between 24 and 100 GHz, allows for extremely wide bandwidths and, consequently, multi-gigabit data rates and low-latency communication. These capabilities are essential for emerging applications such as immersive extended reality (XR), autonomous vehicles, and ultra-reliable low-latency communications (URLLC). However, to fully exploit these benefits, it is crucial to understand and accurately model the radio propagation characteristics specific to the mmWave domain [2].

The propagation of electromagnetic waves in the mmWave frequency range differs significantly from that observed in conventional sub-6 GHz (i.e., FR1) systems. Higher frequencies are inherently associated with increased free-space path loss (FSPL), greater susceptibility to absorption by atmospheric gases and materials, and reduced diffraction and penetration capabilities. As a result, mmWave signals experience severe attenuation, especially in non-line-of-sight (NLOS) conditions, which limits the achievable coverage range. Moreover, common building materials such as concrete, glass, and shielded metal elements occurring in the propagation paths introduce additional losses, further complicating reliable indoor connectivity. These physical phenomena necessitate the development of new propagation models and deployment strategies tailored to the unique characteristics of the mmWave spectrum [2].

Modern wireless systems operating in the mmWave band rely on highly narrow-beam directional antennas and advanced beamforming techniques to mitigate these propagation challenges. By using antenna arrays capable of steering narrow beams toward desired directions, systems employing massive multiple-input multiple-output (MIMO) technology can significantly improve link budget and spatial reuse [3], [4]. Directional transmission and reception not only compensate for increased path loss (PL) but also help reduce interference, enabling dense network deployments. However, using directional antennas fundamentally changes the nature of radio channel measurements and the way propagation models are constructed [5].

Accurate radio propagation models are essential for designing and optimizing wireless links and networks. In the mmWave domain, measurement campaigns typically yield directional PL (DPL) models, representing channel attenuation as a function of the transmitting and receiving antennas' pointing angles. This approach reflects the highly directional characteristics of the propagation environment and the measurement setup [6]. Nevertheless, in many cases, it is desirable to derive omnidirectional PL (OPL) models analogous to those commonly used in sub-6 GHz frequency ranges, as they facilitate network-level simulations and system-wide analyses [6]. One way to obtain such models is by synthesizing an omnidirectional antenna pattern from directional measurements, effectively integrating the received power over all measured directions [7], [8]. The resulting synthesized data can then be used to construct an equivalent OPL model [6].

In [9], we proposed an OPL model synthesis method based on an existing or designated DPL model and multi-elliptical

This research was funded in part by the National Science Center (NCN), Poland, grant no. 2021/43/I/ST7/03294 (MubaMilWave). For this purpose of Open Access, the author has applied a CC-BY public copyright license to any Author Accepted Manuscript (AAM) version arising from this submission.

geometry. This simulation approach using a multi-elliptical propagation model (MPM) [10], [11], [12] provides a systematic framework for performing such synthesis, deriving equivalent omnidirectional attenuation characteristics based on directional measurement data. While the method has been validated for outdoor environments, its applicability in indoor scenarios, characterized by rich multipath propagation and complex reflection patterns, has not yet been fully examined. This paper aims to verify the performance and validity of the developed synthesis method in indoor environments, using empirical data collected in controlled measurement campaigns for two selected mmWave bands. The presented analysis contributes to the ongoing effort of developing reliable and unified propagation models for mmWave frequency bands in future 5G and 6G wireless systems.

The remainder of the paper is organized as follows. Section II shows the general concept of transforming DPL measurements into OPL using the MPM. The measurement scenario and test-bed are described in Section II. Section III focuses on analyzing the measurement results and verifying the synthesis method for the indoor environment. Finally, we conclude the paper in Section IV.

## II. Transformation Concept

The concept of transforming the PL of a radio link defined for directional antennas, in the case of using omnidirectional antennas, comes down to determining the relationship between the powers $P_O(D)$ and $P_D(\boldsymbol{\alpha}, D)$ that represent the received signal strength in a system with omnidirectional and directional antennas, respectively [9]. This relationship defines the attenuation correction factor $w(\boldsymbol{\alpha}, D)$, which depends on both the distance $D$ between the transmitter and receiver and the antenna orientations $\boldsymbol{\alpha}$

$$w(\boldsymbol{\alpha}, D) = P_D(\boldsymbol{\alpha}, D)/P_O(D), \tag{1}$$

where $\boldsymbol{\alpha} = (\alpha_T, \alpha_R)$ defines the directions of maximum radiation $\alpha_T$ and reception $\alpha_R$ of the antennas. This is a simplified notation because the analyzed factor also depends on other antenna parameters, including gains, half-power beamwidths (HPBWs), and patterns.

Note that the PL is inversely proportional to the received signal power. This means that for selected distance $D$, the OPL, $PL_O$, can be written as a function of the DPL, $PL_D$,

$$PL_O(D) = w(\boldsymbol{\alpha}, D) \cdot PL_D(D). \tag{2}$$

Determining the relationship between $P_O(D)$ and $P_D(\boldsymbol{\alpha}, D)$ requires considering the spatial variations in the transmission properties of the propagation environment, which are associated with different antenna systems. This is achieved by using the angular power distributions (APDs) of the received signals, $p_O(D)$ and $p_D(\boldsymbol{\alpha}, D)$, determined for omnidirectional and directional antennas, respectively, in accordance with the following equations [9]

$$P_O(D) = \int_{\Omega} p_O(dD)d\Omega, \quad P_D(\boldsymbol{\alpha}, D) = \int_{\Omega} p_D(\boldsymbol{\alpha}, D)d\Omega, \tag{3}$$

where $\Omega$ represents the range of signal reception angles.

From (1) and (3) it follows that the key issue in the developed attenuation correction method is the determination of APDs, $p_O(\,D)$ and $p_D(\boldsymbol{\alpha}, D)$. This approach uses the spatial structure of the propagation environment in the form of the MPM. A set of confocal ellipses (or semi-ellipsoids in three dimensions) creates the geometric structure of this model, and its detailed description is included, i.a., in [10], [11], [12].

The spatial parameters of each ellipse, i.e., semi-major $a_n$ and semi-minor $b_n$ axes ($n = 1,2, \ldots, N$), are determined based on the power delay profile (PDP), which is closely related to the transmission properties of the propagation environment. The delays $\tau_1, \tau_2, \cdots, \tau_n, \cdots, \tau_N$ at which $N$ local PDP extrema occur, determine these parameters according to the relations [9], [12]

$$a_n = \frac{1}{2}(c\tau_n + D), \quad b_n = \frac{1}{2}\sqrt{c\tau_n(c\tau_n + 2D)}, \tag{4}$$

where $c$ is the lightspeed.

The PDPs used to construct the MPM can be defined based on standard recommendations, such as the Third Generation Partnership Project (3GPP) TS 38.901 [13], or may result from measurements performed in the analyzed propagation environment. In the rest of this paper, we use the discrete PDP from [13] as a tapped delay line (TDL).

The input data set for the developed procedure for determining the attenuation correction factor $w(\boldsymbol{\alpha}, D)$ consists of: the TDL based on 3GPP TS 38.901 [13], radiation patterns of the transmitter and receiver antennas, directions of maximum radiation $\alpha_T$ and reception $\alpha_R$ of the directional antennas, the distance $D$ between the transmitter and receiver, and the DPL measurement $PL_D$ of the analyzed environment. The MPM allows for considering both models and real antenna patterns [14].

The transformation procedure from DPL to OPL is as follows [9]:

- determining the semi-major $a_n$ and semi-minor axes $b_n$ of the selected ellipses based on (4) for the selected PDP;
- determining the APD for omnidirectional antennas, $p_O(\,D)$, using MPM;
- determining the APD for directional antennas, $p_D(\boldsymbol{\alpha}, D)$, using MPM;
- determining the powers $P_O(D)$ and $P_D(\boldsymbol{\alpha}, D)$ based on APDs and (3);
- determining the attenuation correction factor $w(\boldsymbol{\alpha}, D)$ based (1);
- transforming the DPL to the OPL based on (2).

## III. Test-Bed and Measurement Scenario

The measurement campaign was conducted along the corridor on the second floor of a two-story Institute of Communication Systems building at the Faculty of Electronics, Military University of Technology (WAT). The transmitting part of the measurement setup was placed in one part of the corridor just before its narrowing to avoid additional propagation constraints. The receiving part of the channel sounder was moved along the corridor axis, covering twelve receiver antenna positions spaced every 5 m. The receiver locations were arranged at distances ranging from 5 to 60 m from the transmitter antenna. This measurement scenario and the configuration of the transmitting and receiving parts of the channel sounder are illustrated in Fig. 1.

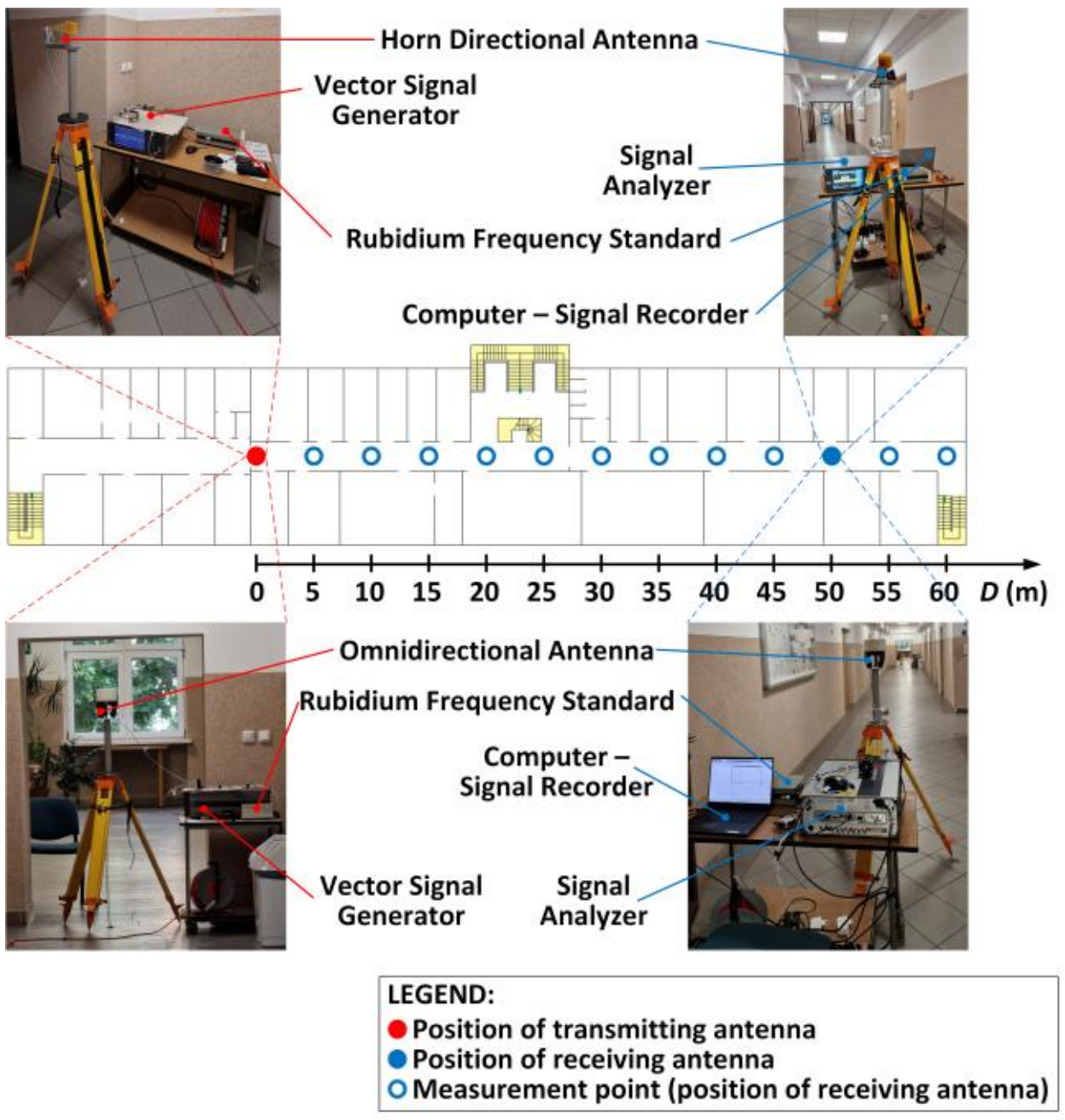

Fig. 1. Measurement scenario and configuration of channel sounder.

The measurements were performed using a wideband channel sounder operating (i.e., its main parts, including a signal generator and analyzer) in the frequency range from 1 MHz to 44 GHz and with a 1 GHz bandwidth. The transmitting part consisted of the Keysight M9384B VXG microwave vector signal generator and a transmitting antenna connected by a feeder. Whereas, the receiving part included a receiving antenna, feeder, the Keysight N9032B PXA signal analyzer, and a computer serving as the signal recorder. Both the generator and analyzer were synchronized using the Stanford Research FS725 rubidium frequency standard to ensure high time and frequency stability. During the campaign, we employed the Eravant SAO-2734030810-KF-S1 Ka-band omnidirectional (frequency range of 26.5 and 40 GHz, 10 deg HPBW in elevation plane, and 7.5 dBi gain) and Eravant SAR-2507-28-S2 waveguide rectangular horn antennas (frequency range of 26.5 and 40 GHz, 7 and 9 deg HPBWs in elevation and azimuth planes, respectively, and 25 dBi gain), identical for the transmitting and receiving sides of the test-bed for OPL and DPL measurements, respectively.

A chirp signal with linear frequency modulation and a bandwidth of 900 MHz was used for channel sounding. The measurements were carried out for two frequency bands, 28 and 38 GHz, and for both antenna types – omnidirectional and directional. This setup enabled a comprehensive characterization of the propagation conditions in the mmWave band for indoor corridor environments.

## IV. Analysis of Measurement Results

Using the developed channel sounder, we registered the sounding signal for two types of antennas (omnidirectional and directional) and for two frequency bands in the mmWave range, i.e., 28 and 38 GHz. The measurements were conducted at twelve receiver positions, equally spaced every 5 m along the central part of the building corridor (see Fig. 1), as described in Section III. For the directional antenna configuration, precise beam alignment was ensured between the transmitting and receiving antennas, corresponding to $\alpha_T = 180°$ and $\alpha_R = 0°$, respectively. This setup minimized angular misalignment losses and ensured that the main lobes of both antennas were perfectly aligned along the line-of-sight (LOS) corridor path.

Based on the recorded sounding signals, we determined the average received power for each measurement point. These results were then used to derive the OPL and DPL values, corresponding to the measurements obtained with omnidirectional and directional antennas, respectively. Fig. 2 depicts the DPL measurement results for both analyzed frequency bands, highlighting the differences in attenuation characteristics between 28 and 38 GHz.

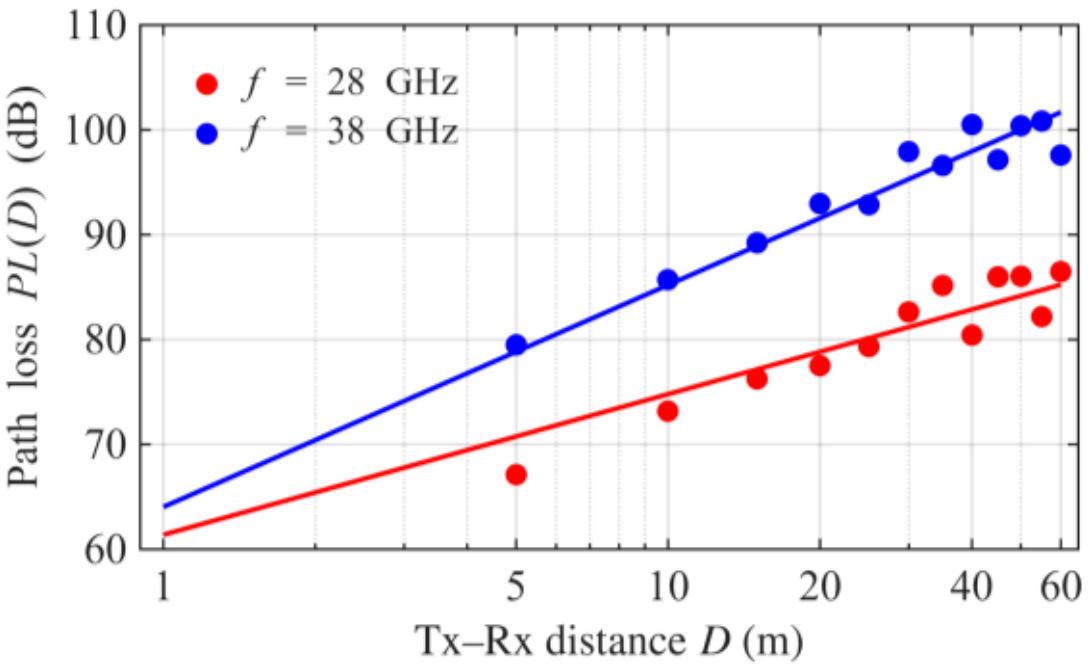

Fig. 2. PL for directional antennas and two analyzed mmWave bands.

Next, the obtained data served as the basis for deriving close-in free space reference distance (CI) PL models. The CI PL models for directional antennas and two mmWave bands presented in Fig. 2 may be described by the following equations

$$
\begin{aligned}
PL_D^{28\text{ GHz}}(D)\text{ (dB)} &= 61.38 + 13.4 \cdot \log_{10}(D), \\
PL_D^{38\text{ GHz}}(D)\text{ (dB)} &= 64.04 + 21.2 \cdot \log_{10}(D).
\end{aligned}
\tag{5}
$$

The measured DPL values served as the basis for the synthesized attenuation procedure, which aimed to determine the corresponding OPL. To achieve this, the synthesis method described in Section II was applied. The procedure employed the MPM, in which the geometric structure of the scattering environment was generated based on the PDP consistent with the 3GPP standard [13] for the LOS indoor scenario. Specifically, the TDL-D model corresponding to a short-delay profile was used for two analyzed frequency bands, 28 and 39 GHz.

In our analysis, we performed calculations for two directional antenna patterns, i.e., actual (simulated from antenna datasheet) and modeled by the sinc function [14]. Creating the sinc models, we used the gains and HPBWs corresponding to the used antennas. Fig. 3 (a) and (b) illustrate actual patterns (red lines) and sinc models (blue lines) of the directional antennas for about 28 and 38 GHz, respectively.

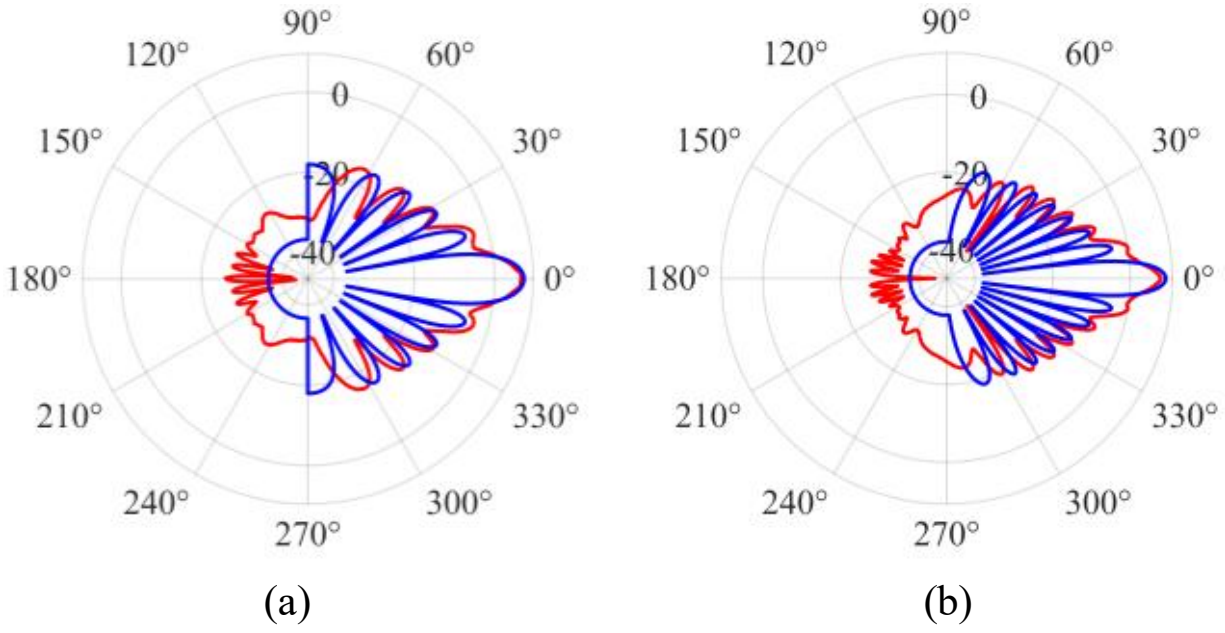

Fig. 3. Actual antenna patterns (red) and sinc models (blue) for about (a) 28 GHz and (b) 38 GHz.

Using the developed MPM-based attenuation transformation procedure, we determined the synthesized OPL from the measured DPL. Figs. 4 and 5 show the measured DPL and OPL and the synthesized OPL for the selected distances $D$ and two mmWave bands, respectively. As expected, a comparison of the results presented in these figures shows that with increasing frequency, the value and change rate of the path loss increases. This means that for 38 GHz the path loss exponents and constant coefficient are greater than for 28 GHz.

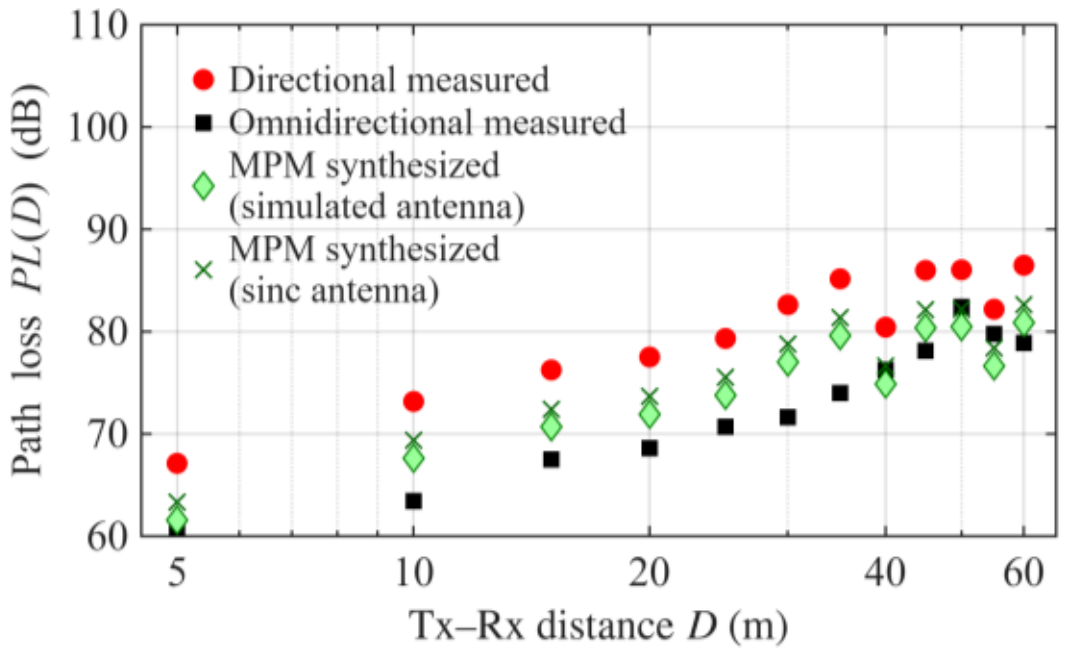

Fig. 4. Measured DPL (red dots) and OPL (black rectangle), and synthesized OPL for actual pattern (green diamond) and sinc model (green cross), and 28 GHz.

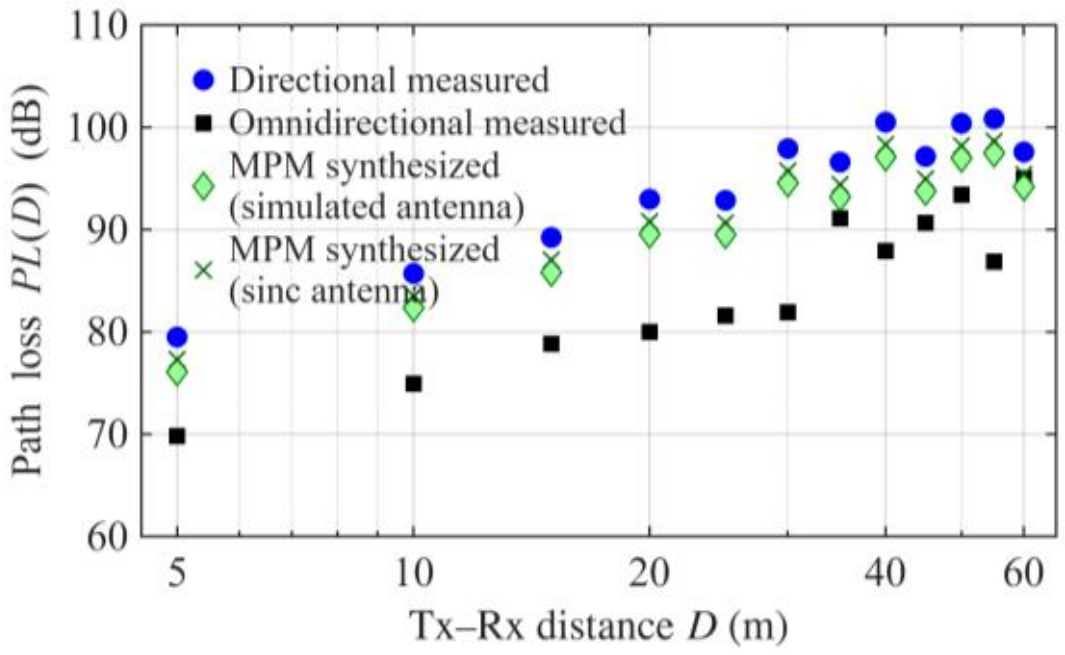

Fig. 5. Measured DPL (blue dots) and OPL (black rectangle), and synthesized OPL for actual pattern (green diamond) and sinc model (green cross), and 38 GHz.

The taken measurements enabled the recreation of the multipath propagation conditions observed in the measurement environment. It facilitated comparing the measured and synthesized OPL values for the selected distances and FR2 bands. The synthesized OPL derived from the MPM-based procedure was subsequently used to verify the applicability of the developed method for indoor environments.

The synthesized OPLs were compared with the measured ones for qualitative evaluation purposes. In this case, we used the following error metrics:

- mean absolute error (MAE)

$$MAE \text{ (dB)} = \frac{1}{K} \sum_{k=1}^{K} \left| PL_o^s(D_k) - PL_o^m(D_k) \right|, \tag{6}$$

- root mean squared error (RMSE)

$$RMSE \text{ (dB)} = \sqrt{\frac{1}{K} \sum_{k=1}^{K} \left( PL_o^s(D_k) - PL_o^m(D_k) \right)^2}, \tag{7}$$

- mean bias error (MBE)

$$MBE \text{ (dB)} = \frac{1}{K} \sum_{k=1}^{K} \left( PL_o^s(D_k) - PL_o^m(D_k) \right), \tag{8}$$

- max absolute error (MaxAE)

$$MaxAE \text{ (dB)} = \max_{k} \left| PL_o^s(D_k) - PL_o^m(D_k) \right|, \tag{9}$$

where $1 \leq k \leq K = 12$, $PL_o^s(D_k)$ and $PL_o^m(D_k)$ are the synthesized and measured OPL for the distance $D_k$ at the $k$th measurement point, respectively.

The analyzed metrics determined for 28 and 38 GHz are included in Tables 1 and 2, respectively. Error values were calculated for two types of antenna patterns, i.e., the actual (simulated) pattern and sinc model.

The obtained results show that the developed DPL-to-OPL transformation method generates larger errors at higher frequency ranges. Furthermore, using the sinc model produces slightly worse results (on average by about 1 dB) than using the actual antenna pattern.

TABLE I. COMPARISON OF OPL SYNTHESIS ERROR METRICS AT 28 GHZ

| **Error metrics** | **Antenna pattern type** | |
| --- | --- | --- |
| | **Actual pattern** | **Sinc model** |
| $MAE$ (dB) | 3.02 | 3.95 |
| $RMSE$ (dB) | 3.34 | 4.58 |
| $MBE$ (dB) | +1.93 | +3.69 |
| $MaxAE$ (dB) | 5.61 | 7.36 |

TABLE II. COMPARISON OF OPL SYNTHESIS ERROR METRICS AT 38 GHZ

| **Error metrics** | **Antenna pattern type** | |
| --- | --- | --- |
| | **Actual pattern** | **Sinc model** |
| $MAE$ (dB) | 6.67 | 7.73 |
| $RMSE$ (dB) | 7.53 | 8.58 |
| $MBE$ (dB) | +6.54 | +7.73 |
| $MaxAE$ (dB) | 12.63 | 13.82 |

When comparing these results obtained under indoor LOS conditions with those reported in [9] for urban outdoor environments in both LOS and NLOS scenarios, it can be concluded that the proposed OPL synthesis method exhibits reduced performance in indoor conditions. This discrepancy can be explained by the distinct propagation conditions of the analyzed environment. The brick corridor effectively acts as a waveguide, confining and channeling the radio waves, whereas in outdoor scenarios, the waves can spread with significantly greater angular freedom.

These observations led to a more in-depth investigation. To this aim, we additionally calculated the OPL by applying an omnidirectional antenna gain computed from the HPBWs in the elevation ($HPBW_e$) and azimuth ($HPBW_a$) planes using the following formula:

$$G_o(dB) \cong \frac{41253}{HPBW_e \cdot HPBW_a}. \tag{10}$$

In this case, the omnidirectional antenna gain is equal to 4.06 dBi. Using this value, the synthesized OPL for 38 GHz was recalculated, and the corresponding error metrics were derived, as summarized in Table III. The obtained errors are approximately 30–50% lower than those presented in Table II, indicating a significant improvement in estimation accuracy. Moreover, applying the sinc model for the directional antenna pattern enabled a more precise reconstruction of the OPL.

TABLE III. Comparison of OPL Synthesis Error Metrics at 38 GHz for Recalculated Omnidirectional Antenna Gain

| Error metrics | Antenna pattern type | |
| --- | --- | --- |
| | **Actual pattern** | **Sinc model** |
| $MAE$ (dB) | 3.92 | 3.35 |
| $RMSE$ (dB) | 5.01 | 4.31 |
| $MBE$ (dB) | –3.34 | –2.15 |
| $MaxAE$ (dB) | 10.70 | 9.51 |

## V. Summary

This paper presented an experimental verification of the synthesized attenuation method applied to indoor environments to derivate OPL models from directional measurement data. The measurement campaign was conducted in a building corridor using a wideband channel sounder operating at 28 and 38 GHz with both omnidirectional and directional antennas. The analysis showed that the proposed DPL-to-OPL transformation yields higher estimation errors at higher frequencies and under indoor LOS conditions than previously reported results for outdoor scenarios. This behavior was attributed to the waveguiding nature of the indoor corridor, which confines radio wave propagation. The method's accuracy can be improved by analytically determining the omnidirectional antenna gain based on its HPBWs. In addition, a measurement-based TDL-D correction is planned to reduce transformation errors.

## ACKNOWLEDGMENT

This work was co-funded by the Czech Science Foundation under grant no. 23-04304L, the National Science Centre, Poland, under the OPUS call in the Weave program, under research project no. 2021/43/I/ST7/03294 acronym ’MubaMilWave’ and by the Military University of Technology under grant no. UGB/22-059/2025/WAT, and chip-to-startup (C2S) program no. EE-9/2/2021-R&D-E sponsored by MeitY, Government of India.